\documentclass[sigconf, nonacm]{acmart}

\setcopyright{none}
\renewcommand\footnotetextcopyrightpermission[1]{}

\usepackage{tikz}
\usetikzlibrary{trees}
\usepackage{booktabs}
\usepackage{array}
\usepackage{longtable}  
\usepackage{multirow}
\usepackage[table]{xcolor}
\usepackage{colortbl} 
\usepackage{graphicx}
\usepackage{enumitem} 
\usepackage{tabularx}

\begin{document}

\title{How addictive are Short-form Videos? Simulating Users to Study Addiction Risk and Identify Addictive Content}
\titlenote{Preprint. Manuscript under review.}

%
%
\author{Denis Savytski}
\email{dsavytski@ucdavis.edu}
\affiliation{%
  \institution{Universify of California Davis}
  \city{Davis}
  \state{CA}
  \country{USA}
}

\author{Stefan Shakeri}
\email{skshakeri@ucdavis.edu}
\affiliation{%
  \institution{University of California Davis}
  \city{Davis}
  \state{CA}
  \country{USA}
}

\author{Alexandr Volkov}
\email{avolkov@ucdavis.edu}
\affiliation{%
  \institution{University of California Davis}
  \city{Davis}
  \state{CA}
  \country{USA}
}

\author{Justin Vaziri}
\email{jsvaziri@ucdavis.edu}
\affiliation{%
  \institution{University of California Davis}
  \city{Davis}
  \state{CA}
  \country{USA}
}

\author{Zhe Zhao}
\email{zao@ucdavis.edu}
\affiliation{%
  \institution{University of California Davis}
  \city{Davis}
  \state{CA}
  \country{USA}
}


\begin{abstract}

The average TikTok user spends 107 minutes daily on the platform, with heavy users exceeding 4 hours~\cite{grant2025tiktok,washingtonpost2025tiktok}.
Despite this high level of consumption, our understanding of short-form video addiction is limited.
Current research focuses predominantly on direct user studies, which are difficult to scale across populations and do not focus on content-level addiction. 
In this paper, we bridge these gaps by deploying social media agents at scale, building on recent advances in LLMs' ability to mimic human responses.
In particular, we construct social media agents that simulate short- and long-form video users and validate that their generated outputs are indistinguishable from real user responses to social media content.
To examine users' addiction tendencies at scale, we adapt and administer the Short Video Addiction Scale (SVAS), a validated psychological instrument, to 5,000 social media agents representing short- and long-form video users, and find substantially higher addiction-related tendencies among short-form video users.
Furthermore, we examine addiction at the content level and use social media agents to develop a reliable, automatic method for identifying short-form videos with more addiction-related features.
Together, these results provide a scalable framework for studying problematic short-form video use from both the user and content perspectives.
\end{abstract}




\maketitle


\section{Introduction}
Short-form video consumption has reached an unprecedented intensity: about one in five U.S. teens report using TikTok almost constantly~\cite{pew2026tiktok}, and roughly 40\% of teen TikTok users say that the platform negatively affects the amount of sleep they get~\cite{pew2026teenexperiences}.
The broader concern over addictive social-media use has become serious enough that Meta and YouTube were found liable in a landmark social-media addiction case in March 2026~\cite{reuters2026socialmedia}.
However, existing scrutiny largely concerns users and platform-level design, leaving the role of short-form video itself poorly understood.

Existing psychological research has developed instruments, such as surveys, to measure problematic short-form video use at the user level.
However, existing studies are limited in two important ways.
First, they rely on direct human studies, which are challenging to scale to large, diverse populations and offer limited ability to systematically compare users based on their observed platform behavior.
Second, they do not focus on content-level addiction, making these tools retrospective: they identify problematic-use tendencies in users after those tendencies have emerged. 
In contrast, analyzing content-level addiction can be preventative and help users avoid addiction in the first place.

\begin{figure*}[t]
    \centering
    \includegraphics[width=\textwidth]{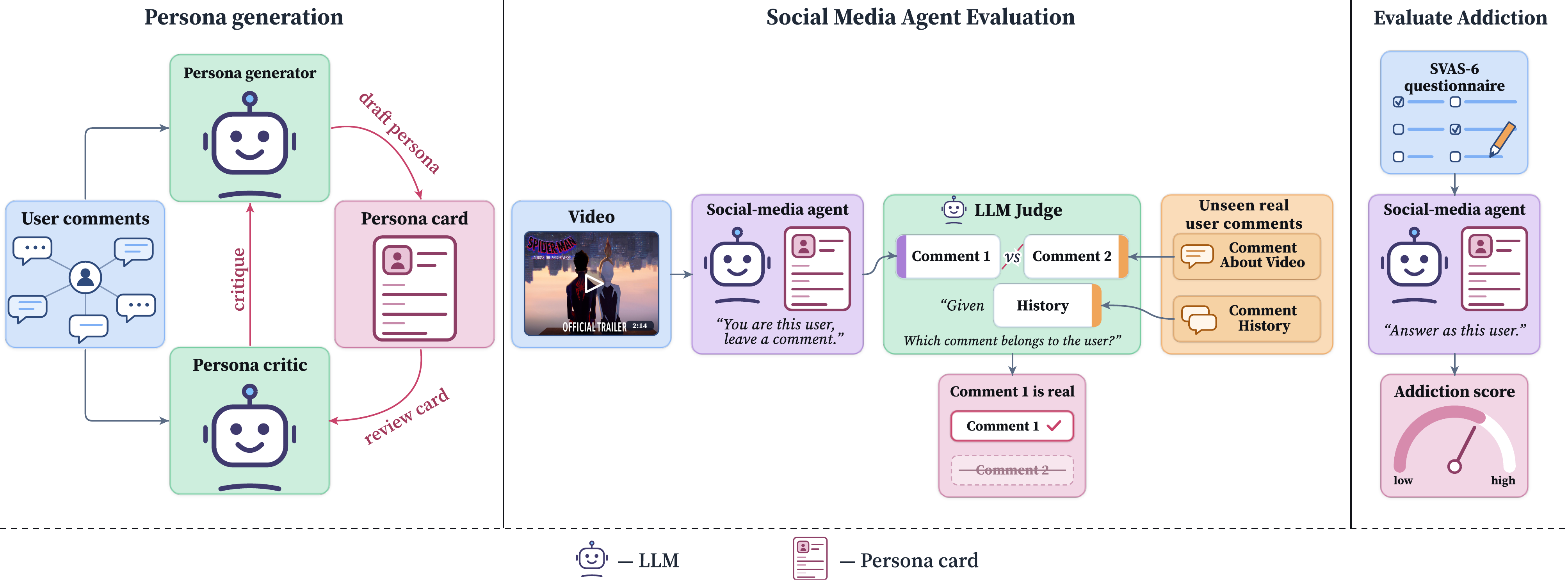}
    \caption{Overview of the social media agent pipeline. User comment histories are summarized into persona cards through iterative generation and critique. The resulting persona-conditioned agents are evaluated by comparing their generated comments with held-out real user comments using an LLM judge. After validation, the agents complete the adapted SVAS-6 questionnaire to measure and compare addiction tendencies across user groups.}
    \label{fig:persona_pipeline}
\end{figure*}

We aim to address both of these limitations by using the success of LLMs in human mimicry. 
Recent works show that conditioned language models can approximate human response distributions~\cite{argyle2023outofone} and generate social-media discussions that are difficult to distinguish from real ones~\cite{bouleimen2026collective}.
Motivated by these findings, we construct social media agents based on YouTube users' comment histories (Figure~\ref{fig:persona_pipeline}). 
The constructed social media agents mimic users and generate outputs that are indistinguishable from real user responses to social media content. 
We use social media agents to analyze the difference between two user groups, and find that short-form video users show substantially higher addiction tendencies than long-form video users.
Furthermore, we use social media agents to extend addiction diagnosis from user space to content space, aggregating their video responses to identify videos with more addictive features (Figure ~\ref{fig:classification_pipeline}).

More specifically, to create a social media agent, we pass a history of a user's past comments to an LLM, which extracts recurring commenting patterns into a persona card.
The card is iteratively criticized and refined to improve the fidelity of user mimicry. 
Conditioning the LLM on the resulting persona card produces a social media agent. 
To evaluate the agent's ability to mimic users, it watches videos and generates comments, which an LLM judge compares against the user's comment on the same video and attempts to distinguish them.
We find that the judge distinguishes agent-generated comments from real user comments at chance level.

After validating the agents' ability to mimic user behavior, we use them for two tasks.
\textbf{User-group comparison}: the first group consists of users who watch short-form videos with durations under 2 minutes, while the second group consists of users who watch long-form videos with durations above 10 minutes. 
Social media agents mimic users in both groups and complete the adapted SVAS-6 questionnaire, allowing us to compare their addiction tendencies. We further extend the same agents from user-level analysis to \textbf{individual video analysis}. 
Using a custom, psychologically grounded codebook, we manually label 500 videos as addictive or non-addictive. 
Social media agents watch videos and answer codebook questions, while a classifier learns to aggregate their responses to identify short-form videos with more addiction-related features.

We found that, at the user level, short-form video users score 17.09 on average on the 30-point scale, compared with 14.72 for long-form video users, a difference of 2.37 points across 5,000 social media agents evenly split between the two groups.
At the content level, aggregating social media agent responses yields a short-video addiction classifier with 79\% accuracy at the selected decision threshold. We apply this classifier to 10,000 YouTube Shorts, identifying 3,107 (31.07\%) as addictive.

Our contributions can be summarized as follows:
\begin{enumerate}
    \item We construct social media agents that mimic real users, and show that their outputs are indistinguishable from those of real users.
    \item We use social media agents to conduct a large-scale comparison of short-form and long-form video users, revealing substantial differences in addiction tendencies measured by an adapted SVAS-6.
    \item We introduce an agent-based method for identifying addiction-related characteristics in individual short-form videos, achieving high ROC-AUC on a human-annotated dataset.
\end{enumerate}


\section{Data Collection}
\label{sec:data_collection}
We gather a dataset of user comments from a video platform to create social media agents and evaluate their ability to mimic users.
Dataset collection depends on the public API that platforms provide, with YouTube exposing the combination of the video- and commenter-level information required by our collection design.
The resulting dataset has broad topical coverage and does not depend on any individual user’s recommendation feed.

\subsection{Platform Selection}

Several video platforms provide public APIs, but most of them expose limited information. Specifically, they do not allow extraction of comments on public videos, which is an essential requirement for our dataset.
YouTube and TikTok stand apart in allowing comment retrieval from videos. 
The crucial difference between the two platforms is that TikTok’s Research API does not expose a stable commenter identifier in comment records, preventing us from reliably linking comments by the same user across videos.
In contrast, YouTube does not have this limitation and also provides both short- and long-form videos within the same platform.
We therefore use YouTube as the data source for our study.

\subsection{Data Collection Pipeline}
\textbf{First}, we performed 10 topical keyword searches: Gaming, Entertainment, Comedy, People \& Blogs, News \& Politics, Howto \& Style, Science \& Technology, Sports, Education, and Film \& Animation.
Each search retrieved 250 video results, from which we retained unique channels.
\textbf{Second}, for every discovered channel, we retrieved up to 200 uploaded videos.
We filtered the resulting videos into short-form ($\leq 2$ minutes) and long-form ($\geq 10$ minutes) pools and processed them independently.
\textbf{Third}, for each video, we collected up to 1,000 top-level comments, retaining both the comment text and the author's channel ID.
\textbf{Fourth}, we linked comments using author channel IDs, producing a mapping from users to their comments.
We retained users with at least 30 comments across at least 3 videos and excluded users above the 95th percentile of the comments-per-video ratio.

\subsection{Sampling Rationale}
The data collection procedure is shaped by the YouTube API, which does not allow comments to be queried directly by user.
Instead, comments must be collected from videos and then linked to individual users.
We expect videos from the same channel to share an audience, prompting us to use channels to gather videos. 
Because these channels are discovered through our initial keyword searches, the resulting sampling frame largely depends on keyword search, which we intentionally keep broad and topical.
In addition to offering a broad selection of users, this design produces user groups with minimal overlap:
among $2963$ short and $7837$ long users, only $64$ were excluded due to overlap.


\section{User Mimicry with Social Media Agents}

To mimic users, we construct \textbf{social media agents} --- LLMs conditioned on user personas that can watch videos, answer questions, and generate comments.
We utilize users' comment histories to construct persona cards, and use held-out comments to evaluate social media agents' ability to mimic users.
Because persona construction requires only user comments, this approach can be applied to large numbers of users.

\subsection{Social Media Agent Construction}
\label{sec:persona_generation}

A persona card is a textual summary of a user's commenting behavior inferred from their comment history.
Each card is grounded in the user's comments and does not contain demographic data or other characteristics unsupported by the user’s comment history. 
Through this format, the persona card provides a compact user representation that can be reused for agent conditioning.
    
To \textbf{construct persona cards}, we utilized Gemini 2.5 Flash and 30 comments per user. Given the user's comment history, the model was tasked with inferring emotional expression, cognitive style, engagement pattern, content orientation, and a representative phrase. 
The model was explicitly instructed to infer information only from observed comments and consolidate the inferred characteristics into a structured text description, producing the baseline persona card.
We then refined the card iteratively: a separate Gemini instance was given the user's comment history together with the generated persona card, and was tasked with critiquing the card.
The critique was fed back to the persona generator and used to revise the card. 
Conditioning an LLM on a persona card produces a social media agent.

\subsection{Social Media Agent Evaluation}
The goal of this evaluation is to establish whether social media agents can generate comments that resemble the target user's real comments.
We split each user's comments into three disjoint sets: persona construction, comment generation, and judge context, containing 30, 3, and 20 comments, respectively.
The \textbf{persona construction} set is used only to construct the persona card.
For each comment in the \textbf{comment generation} set, the social media agent watches the corresponding video and produces a new comment.
An LLM judge then receives the generated comment and the real comment left by the user on the same video.
Conditioned on the 20-comment \textbf{judge context}, the model identifies which of the two candidate comments was written by the user.
Judge accuracy is defined as the fraction of trials in which the real comment is correctly identified, with $0.5$ corresponding to chance-level discrimination. 

\begin{figure}[t]
    \centering
    \includegraphics[width=\columnwidth]{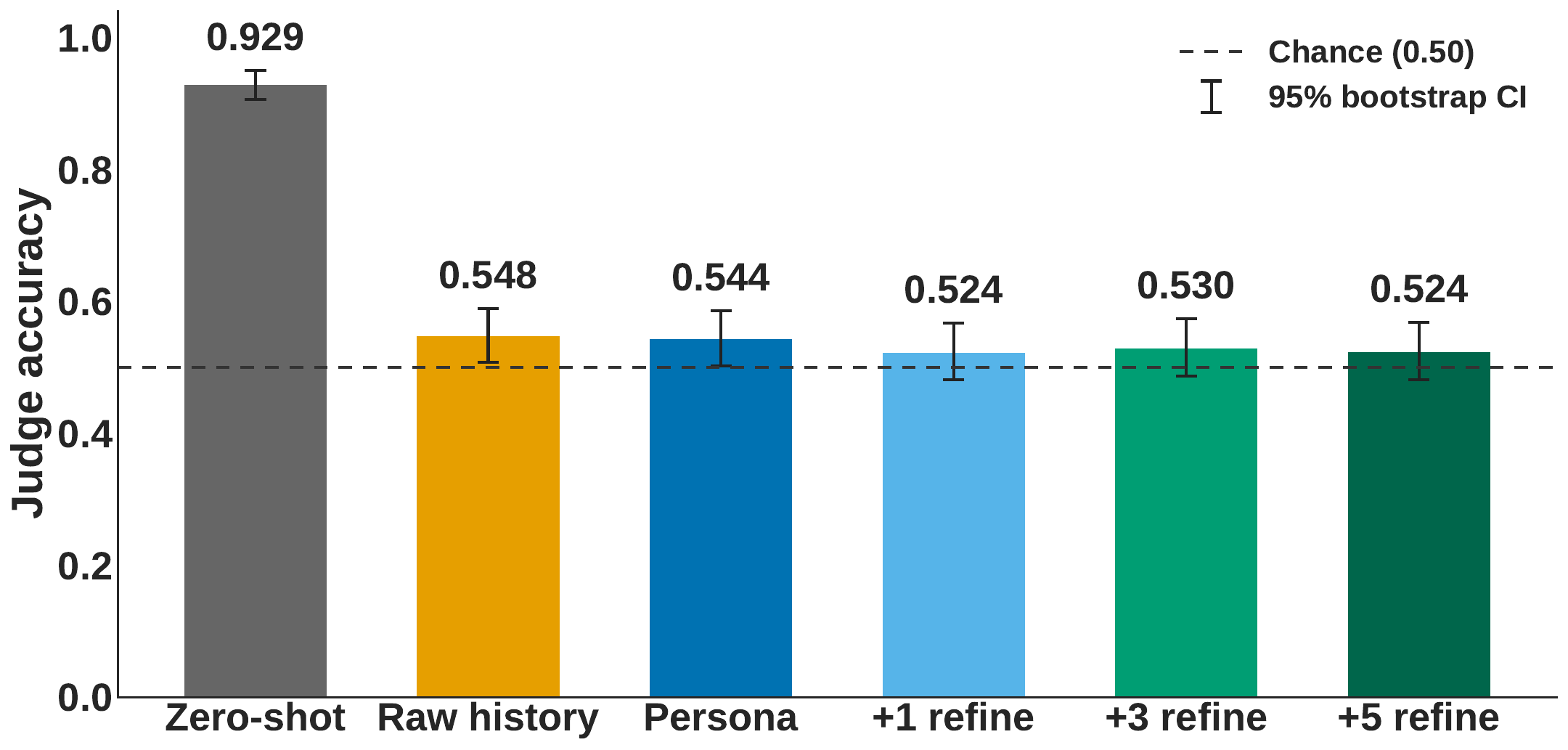}
    \caption{
        Real--synthetic comment discrimination across persona construction methods. Results are computed over 200 users, including 100 short-form and 100 long-form users. Bars show mean persona-level judge accuracy, and error bars show 95\% persona-bootstrap confidence intervals. Each persona contributes nine judgments (three held-out videos $\times$ three judge runs). The dashed line denotes chance-level discrimination ($0.5$).
    }
    \label{fig:persona_fidelity}
\end{figure}

Figure~\ref{fig:persona_fidelity} shows the real--synthetic comment discrimination accuracy across persona construction methods.
Without user-specific conditioning (zero-shot), the task is trivial, and the judge distinguishes real comments with an average accuracy of $0.929$.
Supplying comments from the persona construction set significantly improves the agent's ability to mimic the user, reducing the average discrimination accuracy to $0.548$.
However, the $95\%$ bootstrap CI, $[0.508, 0.589]$, indicates that the judge differentiates between real and generated comments better than chance.

We further decrease discrimination accuracy by using \textbf{persona cards}.
By themselves, they do not improve the average accuracy ($0.544$ vs.\ $0.548$). However, this representation allows us to iteratively refine the persona cards.
We find that refinement further reduces judge discrimination accuracy, but additional iterations do not provide consistent gains. 
A single refinement iteration achieves accuracy near chance, while three and five iterations produce similar results without a clear improvement.
Therefore, in subsequent sections we utilize a persona card with a single refinement iteration, which yields a $95\%$ bootstrap CI of $[0.482, 0.567]$. 
This produces a social media agent whose generated comments cannot be reliably distinguished from the corresponding user's real comments above chance.

\section{Addiction Tendencies in Short- vs. Long-Form Video Users}
\label{sec:problematic-use}

The previous section showed that under direct comparison, textual responses of social media agents cannot be reliably distinguished from those of real users above chance.
Since questionnaires require only textual responses, we use the correspondence between agents' and users' responses to approximate users' answers to an adapted addiction-measuring questionnaire. 
We apply adapted questionnaires to agents representing short-form video users and agents representing long-form video users to compare addictive tendencies in both populations.

\subsection{Adapted SVAS-6}
We ask whether social media users who watch short-form videos differ systematically from those who watch long-form videos in their addictive tendencies.
Existing instruments, such as SVAS-MSS~\cite{ye2025svas-mss} and TikTok Addiction Scale~\cite{galanis2024tiktokaddictionscale}, often rely on context-specific items, such as those about work or school performance.
Therefore, we use the Short-Videos Addiction Scale (SVAS-6)~\cite{katsiroumpa2025svas6}, which asks more general questions.
Each item corresponds to one component of the components model of addiction~\cite{griffiths2005components}: salience, mood modification, tolerance, withdrawal, conflict, and relapse.
The original SVAS-6 items were designed for direct self-report by human respondents and cannot be applied unchanged to social media agents.
We therefore make minimal adaptations to the wording, preserving the original six addiction components and the intended meaning of each item while reformulating them so that they can be answered from the information available to the agents.
This follows a broader pattern of adapting established addiction measures to new platforms and populations. 
SVAS-6 itself builds on the TikTok Addiction Scale–Short Form, adapting its six items from TikTok-specific use to short-video viewing across platforms~\cite{galanis2026ttassf,katsiroumpa2025svas6}. 
A parallel adaptation modifies the Bergen Facebook Addiction Scale into a short-video addiction measure for Chinese adolescents~\cite{andreassen2012facebook,jiang2025svas}.
Because the adaptations preserve the original constructs and primarily involve rephrasing, we retain the original SVAS-6 threshold as a reference point. 
However, because the agent-adapted instrument has not undergone independent psychometric validation, we do not interpret this threshold as a validated diagnostic cutoff for the simulated responses.
Instead, we use the resulting score to measure the difference in addictive tendencies between two groups. The resulting 6 items are:

\begin{enumerate}
    \item{Salience: I frequently think about short-form videos even when I am not watching them.}
    \item{Mood modification: I tend to turn to short-form videos when I want to avoid or numb out from something uncomfortable.}
    \item{Tolerance: I consistently watch more short-form video content than I intend to.}
    \item{Withdrawal: I express frustration or dissatisfaction when access to short-form video content is disrupted or unavailable.}
    \item{Conflict: My engagement with short-form video content gets in the way of other things I need or want to do.}
    \item{Relapse: I return to short-form video content repeatedly even after expressing a desire or intention to cut back.}
\end{enumerate}
Each item is scored from  1 to 5, and summing them produces the SVAS-6 score ranging from 6 to 30.

\subsection{Short- vs.\ Long-Form Comparison}

\begin{figure}[t]
    \centering

    \includegraphics[width=\linewidth]
        {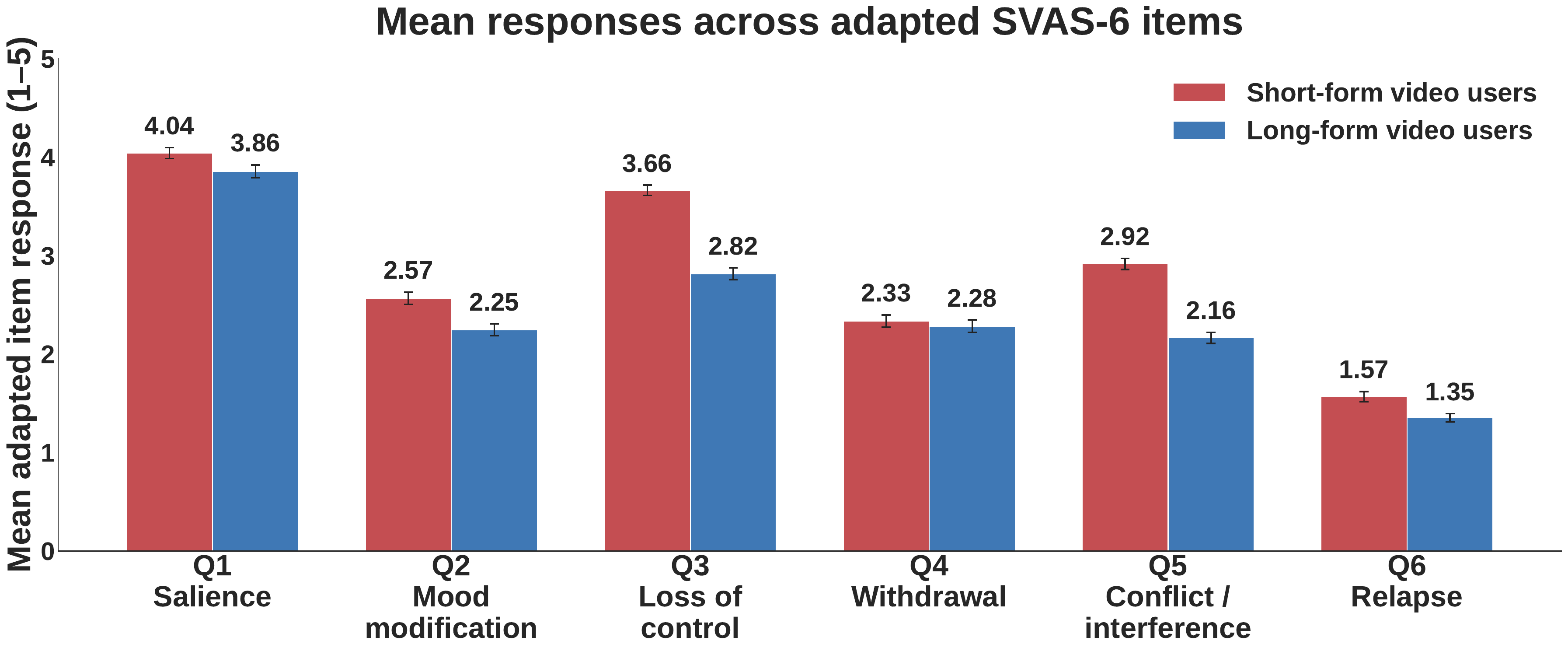}
    \par
    {\small (a) Mean item responses.\par}
    \ref{fig:svas6_comparison}

    \medskip

    \includegraphics[width=\linewidth]
        {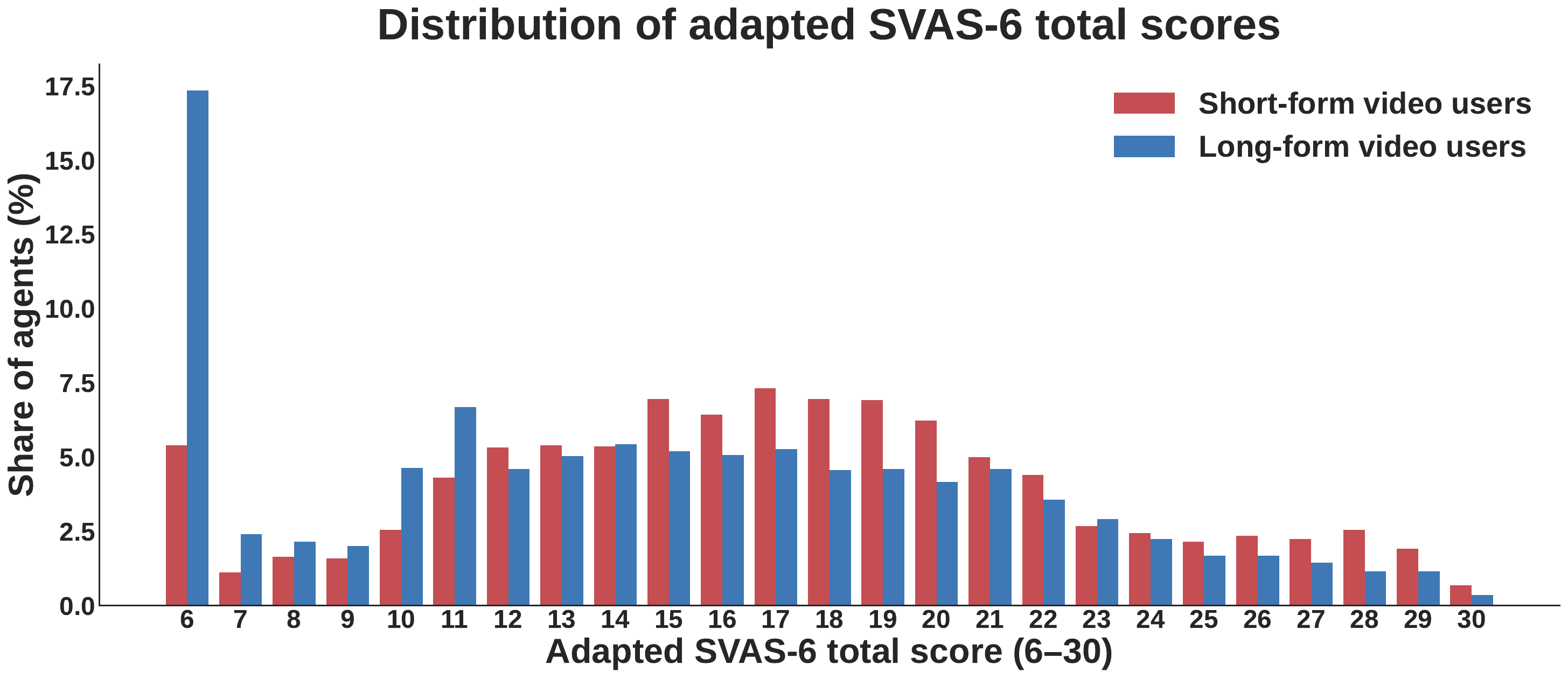}
    \par
    {\small (b) Distribution of mean total scores.\par}

\caption{
Adapted SVAS-6 scores for $2{,}500$ short-form and
$2{,}500$ long-form agents.
Mean total scores are $17.09$ ($0.23$) and $14.72$ ($0.25$),
respectively, with short-form agents scoring $2.37$ points higher
(Welch's $t$-test, $p=2.03\times10^{-42}$).
(a) The per-question breakdown shows significantly higher
short-form scores on five of six items
(Holm-adjusted $p<0.001$)n.
(b) Total-score distributions show long-form agents more concentrated at lower scores
and short-form agents more prevalent across the middle-to-high
score range.
95\% CIs are shown as half-widths in parentheses and as error bars.
}

    \label{fig:svas6_comparison}
\end{figure}

\begin{figure*}[t]
    \centering
    \includegraphics[width=\textwidth]{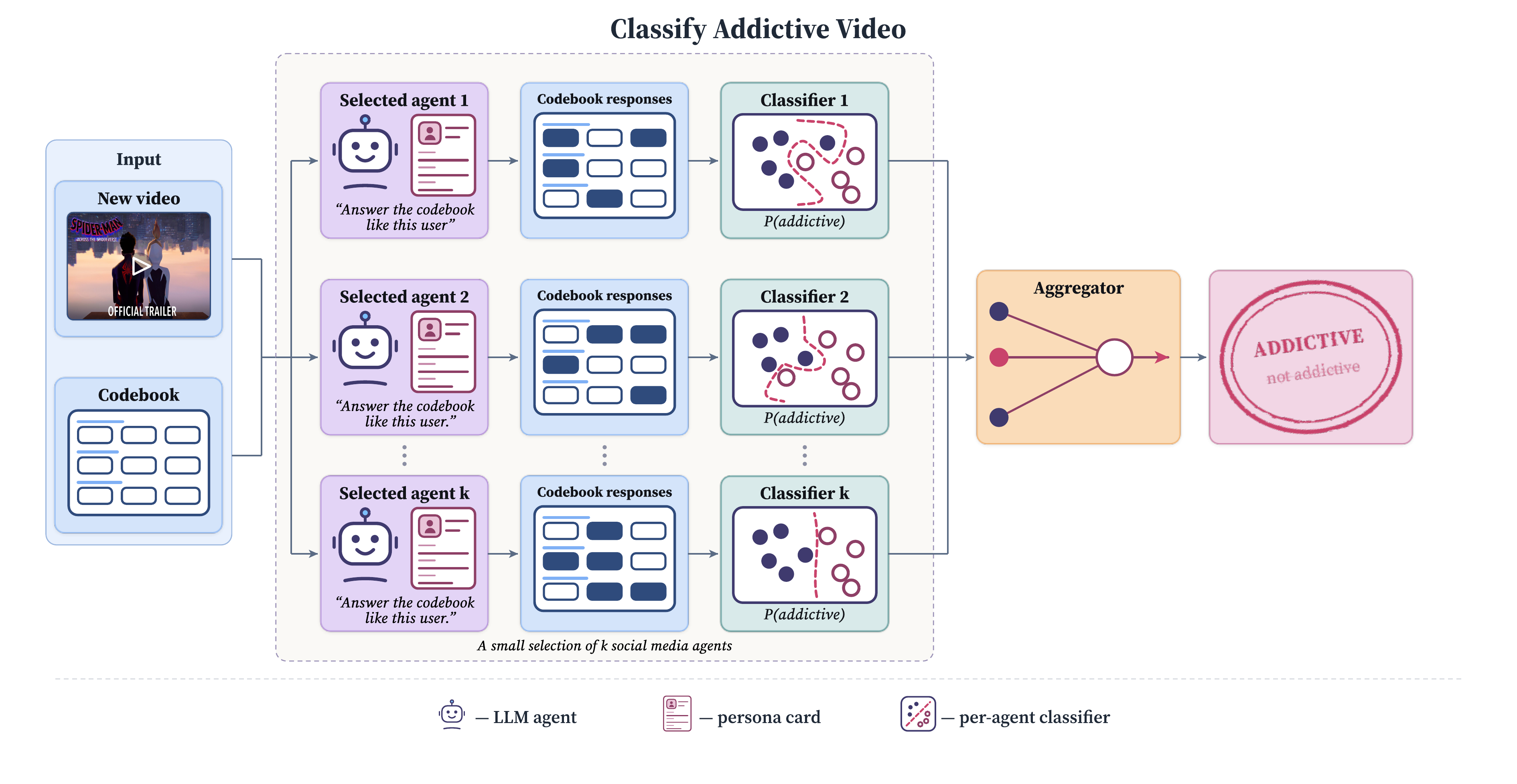}
    \caption{Overview of the video-classification pipeline. Persona-conditioned
    social media agents watch each video and answer the nine codebook questions.
    Agent-specific classifiers map these responses to addiction probabilities,
    and a selected panel of complementary classifiers is aggregated to produce
    the final video-level prediction.}
    \label{fig:classification_pipeline}
\end{figure*}

Unlike conventional psychological surveys, which rely on direct recruitment and questionnaire administration, our setup allows the same instrument to be applied to large populations derived from observed platform behavior. This enables us to compare short-form and long-form users at scale without requiring direct participation from each user.

We administer the adapted SVAS-6 to 2,500 social media agents representing short-form video users and 2,500 agents representing long-form video users, averaging three survey runs to obtain one total score per agent.
Using Welch’s two-sample t-test to compare the two independent groups, we find that agents representing short-form video users score 2.37 points higher on average: 17.09 (0.23) versus 14.72 (0.25), with 95\% CI half-widths in parentheses.
Moreover, the item-level breakdown (Figure~\ref{fig:svas6_comparison}a) shows statistically significantly higher scores among agents representing short-form video users on five of six items after Holm correction, indicating that the difference extends across multiple questionnaire components.
Questions Q3 and Q5 have the largest differences, suggesting that groups differ in watching more than intended and viewing interfering with other activities. Whereas question Q4 (withdrawal) shows no significant group difference. One possible explanation is that reactions to disrupted access are less directly reflected in the comment histories used to construct the personas, leaving less information to distinguish the groups on this dimension.

The total-score distributions (Figure~\ref{fig:svas6_comparison}b) show a systematic difference across several score ranges. Agents representing long-form video users are more prevalent below the reference cutoff of 15, whereas agents representing short-form video users are more prevalent at or above it, particularly in the 15–20 and 25–30 ranges. 
A substantially larger proportion of agents representing long-form video users also receive the minimum total score of 6, corresponding to a response of 1 on each of the six items.
This reflects minimal evidence of problematic-use tendencies across all measured components, while agents representing short-form video users more frequently produce elevated scores. 
Together, the item-level and distributional findings show systematically higher problematic-use scores among agents representing short-form video users across multiple questionnaire components and score ranges.

\begin{table*}[t]
\centering
\caption{Operational definitions of the nine video-level codebook features.}
\label{tab:coding-scheme}
\small

\begin{tabularx}{\textwidth}{@{}lX@{}}
\toprule
\textbf{Subcategory} & \textbf{Operational Definition} \\
\midrule

\multicolumn{2}{@{}l}{\textbf{1. Visual \& Editing Mechanics}} \\

High-Frequency Pacing &
\textit{Video exhibits rapid cutting} and an overall fast-paced feel. \\

Dynamic Subtitles &
\textit{Subtitles use progressive appearance or visual emphasis}, including word-by-word appearance, animation, highlighting, color changes, or other effects that actively draw attention to the text. \\

Visual ASMR &
\textit{Video centers on a visually satisfying process} or close-up manipulation of objects (e.g., slime, kinetic sand cutting, organizing, restoration, assembly). \\

\midrule

\multicolumn{2}{@{}l}{\textbf{2. Auditory Mechanics}} \\

Audio-Driven Editing &
\textit{Visual content is consistently made to follow the audio} (e.g., dances, edits, actions synced to a beat). \\

High Stimulation Audio &
\textit{Sounds are intentionally amplified or emphasized} for a satisfying sensory effect (e.g., crunching, tapping, marbles dropping, whispering). \\

Sound Effects &
\textit{Post-production sound effects are used} to enhance or emphasize content (e.g., swooshes, pops, dings, cash registers, meme sounds). \\

\midrule

\multicolumn{2}{@{}l}{\textbf{3. Narrative \& Content Mechanics}} \\

Hook &
\textit{The first few seconds present a dramatic, surprising, or visually intense moment} rather than a calm or normal introduction. \\

Anticipation &
\textit{Video explicitly builds anticipation for a later moment} (e.g., ``watch till the end,'' ``this is how...,'' ``wait for it,'' an unanswered question, countdowns, rankings, tier lists). \\

Unresolved Ending &
\textit{Video ends before resolving the main reveal, outcome, conflict, or payoff}, or redirects viewers elsewhere for resolution (e.g., cliffhangers, interrupted reveals, unseen results, ``Part 2''). \\

\bottomrule
\end{tabularx}
\end{table*}


\section{Video-Level Addiction Measurement}
We operationalize findings from prior psychological and behavioral addiction research into a practical framework for annotating addiction-related characteristics of individual short-form videos.
To achieve this, we develop a custom codebook based on observable video features and use it to manually annotate a dataset of 500 short-form videos.

\subsection{Codebook}\label{sec:codebook_creation}

\textbf{Theoretical Grounding and Feature Derivation.}
We begin with the stimulus-organism-response (SOR) account of short-form video addiction, which proposes that addictive behavior is predicted by an internal flow state characterized by enjoyment, concentration, and time distortion~\cite{qin2022addiction}.
This flow state is shaped by two types of stimuli: system quality and information quality.
System quality captures platform-level properties and is the dominant predictor of flow, but cannot be attributed to an individual video and is therefore unavailable to us. 
Information quality is observable at the content level and contributes to enjoyment and concentration, but has little effect on time distortion.

We fill this gap by using structural-characteristic accounts from two adjacent behavioral addictions: video gaming and gambling, both of which identify engagement mechanisms that can be observed at the level of individual content.
Neurobiologically, internet gaming disorder and short-video addiction have been described as sharing overlapping mechanisms involving reward processing, inhibitory control, cue reactivity, and habit formation~\cite{jin2026neurobiologyInternetAddiction}.
Prior work has also drawn parallels between short-form video consumption and gambling mechanisms, particularly variable rewards, uncertainty about the next item, and anticipation of rewarding content~\cite{voinea2024slotMachines}.

From the video gaming literature, we use the concept of “juiciness” to capture sensory reinforcement through visual and auditory feedback~\cite{kao2020juiciness,wood2004structural,hull2013videoGameCharacteristics}. 
Gambling research contributes structural mechanisms related to anticipation and continuation, including short reward intervals, near-miss effects, continuation cues, and persistent audiovisual activity~\cite{griffiths1993fruit}.
We further use the Hook Model---trigger, action, variable reward, and investment---to connect these mechanisms to repeated engagement with social media content~\cite{ali2023foggHook}.
Together, these accounts motivate three observable dimensions of individual videos: \textbf{visual sensory design}, \textbf{auditory sensory design}, and \textbf{anticipation/continuation structure}. Table~\ref{tab:coding-scheme} defines the corresponding features.

\textbf{Feature Categories.}

\textit{1. Visual \& Editing Mechanics.}
How the visual stream is composed and edited to capture and hold attention. 
\emph{High-Frequency Pacing} (rapid cutting, fast overall pace) compresses information delivery and maintains engagement, corresponding to the conciseness construct in the SOR model~\cite{qin2022addiction} and to rapid-motion visual reward cues.
\emph{Dynamic Subtitles} (word-by-word appearance, animation, highlighting, color changes) generate continuous visual cues that capture gaze~\cite{cherkasova2018winning}.
\emph{Visual ASMR} (satisfying close-up processes, e.g. slime, kinetic sand, restoration, or assembly) is the video analog of tightly coupled, satisfying visual feedback in gaming~\cite{kao2020juiciness}. 

\textit{2. Auditory Mechanics.}
How the audio channel is used to keep attention.
\emph{Audio-Driven Editing} (visual cuts and actions timed to follow the beat) reflects the integration of music and video into a single reinforcing stream~\cite{qin2022addiction}.
\emph{High Stimulation Audio} (intentionally amplified crunching, tapping, or whispering) supplies the loud, satisfying sensory activity that slot machine design uses to signal constant activity and reward~\cite{griffiths1993fruit}.
\emph{Sound Effects} (post-production swooshes, pops, dings, cash registers, etc.) are juiciness in the audio channel; amplified feedback that emphasizes moments and rewards attention~\cite{kao2020juiciness}. 

\textit{3. Narrative \& Content Mechanics.}
Anticipation and continuation structure that builds the time distortion pathway that information quality alone does not supply~\cite{qin2022addiction}.
\emph{Hook} (an immediate dramatic, surprising, or visually intense opening) acts as a trigger that drives continued viewing~\cite{ali2023foggHook}.
\emph{Anticipation} (explicit ``watch till the end,'' countdowns, rankings, tier lists, or a deferred question) engineers reward anticipation and variable reward~\cite{ali2023foggHook, voinea2024slotMachines}.
\emph{Unresolved Ending} (cliffhangers, interrupted reveals, withheld results, ``Part 2'') propels the near-miss / buildup-without-resolution mechanism and functions as a continuation cue toward the next video~\cite{griffiths1993fruit, voinea2024slotMachines}. 

\textbf{Decision Rule.} Each of the nine subcategories is annotated as present or absent.
A category is activated when at least one of its subcategories is present.
A video is labeled \textbf{Addictive} if at least two of the three categories are activated, and \textbf{Non-Addictive} otherwise.
This rule requires evidence from multiple dimensions of the codebook rather than allowing a single isolated feature to determine the final label.

\subsection{Human Annotation}
Three human annotators used the codebook outlined in section \ref{sec:codebook_creation} to label a separate pool of videos.
The annotators iterated on the codebook through several rounds of initial annotations on a smaller subset of videos before fixing the codebook definitions used for the final 500-video dataset.
While the dataset in section \ref{sec:data_collection} contained short YouTube videos collected through the channel-based pipeline, the annotation dataset was collected using a
broader set of keyword searches to increase topical diversity.
The annotation set consisted of YouTube Shorts under 90 seconds that could be understood in English or without relying on spoken language, as the annotators primarily speak English.
The annotators made their decisions based only on observable properties of the video: transcript, captions, audio description, visual elements, pacing, and structural design. 
They did not speculate about the recommendation algorithm, platform, or creator intent.

Each video was independently evaluated by at least two annotators, who labeled the nine codebook features as present or absent. The corresponding \textbf{Addictive} or \textbf{Non-Addictive} label was produced using the decision rule defined in Section~\ref{sec:codebook_creation}. If the first two annotators agreed on the final label, that label was retained; otherwise, a third annotator independently evaluated the video, and the majority label was used. Annotators did not see one another's judgments before completing their annotations. In the final dataset, 31.6\% of videos were labeled addictive, with 81.4\% exact inter-annotator agreement and Gwet's AC1 of $0.678$.


\section{Identifying Addictive Short Videos}
We used the 500 video dataset established in the previous section to develop a classification algorithm that, given a short-form video, predicts whether it is addictive according to the codebook.
Video classification tasks usually involve targets that are intrinsic to the content, whereas addiction characteristics are partially defined through how viewers respond to the content.
Therefore, the algorithm uses social media agents to obtain diverse responses to each video and aggregates them into the final prediction, allowing it to capture response-dependent signal that video representations alone may miss.
Even though the algorithm relies on the codebook to define response features, the model aggregation mechanism is codebook-agnostic and can be applied to alternative codebooks without changing the overall pipeline.
The final classifier achieves an ROC-AUC of $0.807$ and $79\%$ accuracy at the selected decision threshold.
We apply the algorithm to label $10{,}000$ YouTube Shorts, of which $3{,}107$ ($31.07\%$) are classified as addictive.

\subsection{Classification Algorithm}
We sampled 30 (15 short-form and 15 long-form) personas generated in Section~\ref{sec:persona_generation}, and conditioned two different MLLMs on each persona: Gemini-2.5-Flash and Qwen3-VL-8B-Instruct.
The resulting 60 social media agents watched the human-annotated videos and answered codebook questions.
We found that using in-context learning (ICL) to provide social media agents with worked examples of annotated videos improved the final classification performance.
Each in-context example contained the \textbf{human-assigned video label}, the annotators' \textbf{nine codebook responses}, a \textbf{textual description of the video}, and a \textbf{rationale explaining the annotators' responses}.
The description and rationale for each example were generated once by a separate Gemini instance.
Each agent was provided with three in-context examples and was instructed to respond like the user it was mimicking.
After this response-generation stage, each of the 60 social media agents produced nine binary codebook responses and corresponding rationales for each of the remaining 497 videos (3 videos were used for ICL examples).

We trained a random forest classifier~\cite{breiman2001randomforests} for each social media agent using its nine binary codebook responses as features.
Although the agent-specific classifiers are correlated because many share the same underlying MLLM backbone, they make partially different errors across videos. 
We aggregate their output probabilities by averaging, allowing complementary errors to partially offset one another.
The remaining challenge is therefore to select a subset of agents whose classifiers provide the most complementary predictions.

To select agents for aggregation, we used greedy forward selection on the validation set. We first evaluated all pairs of agent-specific classifiers and selected the pair with the highest validation performance.
Then, we iteratively considered adding each remaining classifier to the selected panel, and retained the classifier that provided the largest additional improvement.
This process continued while adding another classifier yielded an AUC improvement greater than $0.001$.
In our experiments, a panel of four classifiers achieved the best validation performance.
The resulting panel contained two Gemini agents and two Qwen agents, with three conditioned on long-form video user personas and one on a short-form video user persona.
At inference time, as illustrated in Figure~\ref{fig:classification_pipeline}, we: (1) have each selected social media agent watch the input video and answer the nine codebook questions; (2) map the nine binary responses to an addiction probability using the corresponding random forest classifier; (3) average the probabilities produced by the four selected classifiers; and (4) classify the video as addictive when the aggregated probability exceeds the selected decision threshold.

\subsection{Classification Results}
Table ~\ref{tab:main_results} shows the results separated into 3 main categories: Single MLLM, Video Representation, and Response Aggregation. 
\begin{table}[t]
\centering
\caption{ROC-AUC for addictive-video classification.
All main results use nested 5-fold cross-validation.
The final discovery row uses label-aware selection over the full labeled set
and is reported only as an upper-bound analysis.}
\label{tab:main_results}
\small
\setlength{\tabcolsep}{4pt}
\begin{tabular}{lc}
\toprule
\textbf{Method} & \textbf{AUC} \\
\midrule

\multicolumn{2}{l}{\textit{Single MLLM}} \\
Gemini, direct codebook rule
    & 0.627 \\
Gemini + ICL, codebook rule
    & 0.659 \\
Gemini + response classifier
    & 0.759 \\
Gemini + ICL + response classifier
    & 0.772 \\

\midrule
\multicolumn{2}{l}{\textit{Video representation baselines}} \\
VideoMAE + classifier
    & 0.591 \\
VideoMAE + LoRA + classifier
    & 0.581 \\
V-JEPA2 + classifier
    & 0.665 \\
V-JEPA2 + LoRA + classifier
    & 0.693 \\
InternVideo + classifier
    & 0.687 \\
InternVideo + LoRA + classifier
    & 0.713 \\

\midrule
\multicolumn{2}{l}{\textit{Response aggregation (all methods use ICL + response classifiers)}} \\
Gemini greedy selection (no personas)
    ~ & 0.770 \\
Gemini personas greedy selection
    & 0.794 \\
Gemini + Qwen (no personas)
    & 0.797 \\
Gemini + Qwen personas, greedy selection
    & \textbf{0.807} \\

\midrule
\multicolumn{2}{l}{\textit{Discovery analysis}} \\
Label-aware agent-panel oracle
    & 0.823 \\

\bottomrule
\end{tabular}
\end{table}

\textit{Single MLLM}. 
In the single-MLLM setting, Gemini answered the codebook questions and applied the decision rule from Section~\ref{sec:codebook_creation}. 
It did not use a persona card and achieved an ROC-AUC of $0.627$. Adding ICL slightly improved ROC-AUC to $0.659$.
Instead of collapsing the codebook responses into a single label using the fixed decision rule, we then trained a classifier directly on the nine binary responses, increasing ROC-AUC to $0.759$. 
Combining this approach with ICL further increased ROC-AUC to $0.772$.

\textit{Video representation baselines}. Video representation models followed a different pipeline: the video was first encoded into a learned representation, and a classifier was trained directly on those embeddings to predict the final video label. In the LoRA variants, the video encoder was additionally adapted during training. Across the tested architectures, these methods underperformed the response-based approaches: the strongest video-representation model, InternVideo with LoRA, reached $0.713$ ROC-AUC, compared with $0.772$ for a single Gemini model using ICL and codebook-response features. This result suggested that models relying solely on video representations struggled with labels that were not entirely intrinsic to the content. To address this limitation, we modeled user responses to the video and aggregated the resulting predictions.

\textit{\textbf{Response aggregation.}}

Aggregating multiple responses can improve the final classification performance when the underlying predictors make complementary errors.
We used two methods to improve response diversity: different personas and different LLM backbones.
In our task, repeated runs of the same neutral Gemini model (no persona) produce highly similar responses and consequently make largely overlapping errors.
We observed that greedy selection over repeated neutral Gemini runs yielded little to no additional improvement as the selection pool grew.
This motivated our comparison with persona-conditioned agents: expanding the pool for neutral Gemini added largely redundant predictors, whereas persona conditioning produces more diverse responses. A five-persona Gemini panel provided AUC similar to a singl(((e Gemini ($0.774$), while greedy selection over persona-conditioned agents gave $0.794$.

A second source of diversity came from using different MLLM families. 
Combining neutral Gemini and Qwen reached $0.797$ ROC-AUC, suggesting that cross-model families made partially complementary errors.
We therefore combined both sources of diversity by performing greedy selection over the classifiers produced by persona-conditioned Gemini and Qwen agents on the validation set.
With agent selection performed using only the training and validation data, this procedure achieved our main ROC-AUC of $0.807$. We discuss model- and persona-level complementarity, as well as the limitations of scaling the agent pool, in the next subsection.

Finally, we distinguish the main result from a discovery analysis in which persona selection had access to labels across the full annotated dataset. Under this oracle setting, ROC-AUC reached $0.823$. Because the selected panel could not be identified without access to held-out labels, we did not treat this value as a valid estimate of performance on unseen data. Instead, it indicates the potential headroom available if highly complementary personas could be selected reliably. The remaining challenge is therefore to identify such complementary personas without using test labels.

\begin{figure}[t]
    \centering

    \includegraphics[width=\linewidth]
        {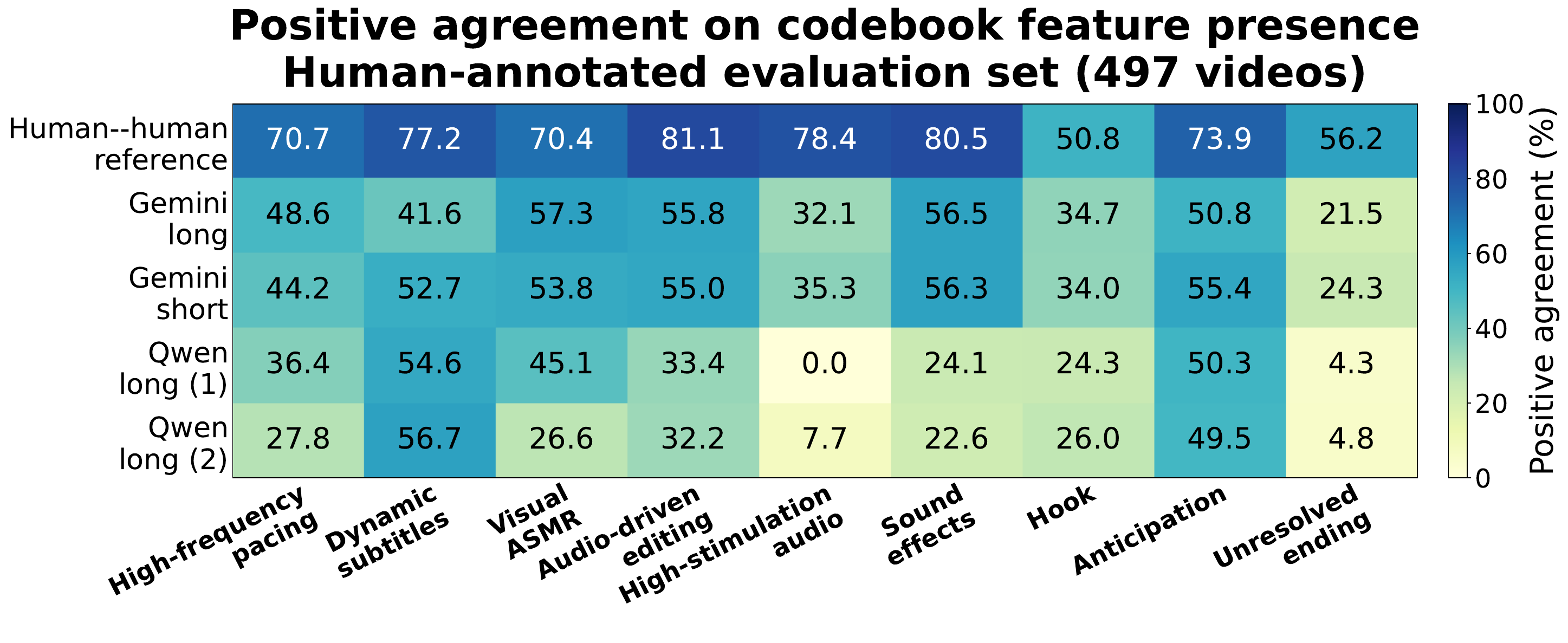}
    \par
    {\small (a) Agreement with human feature judgments.\par}

    \smallskip

    \includegraphics[width=\linewidth]
        {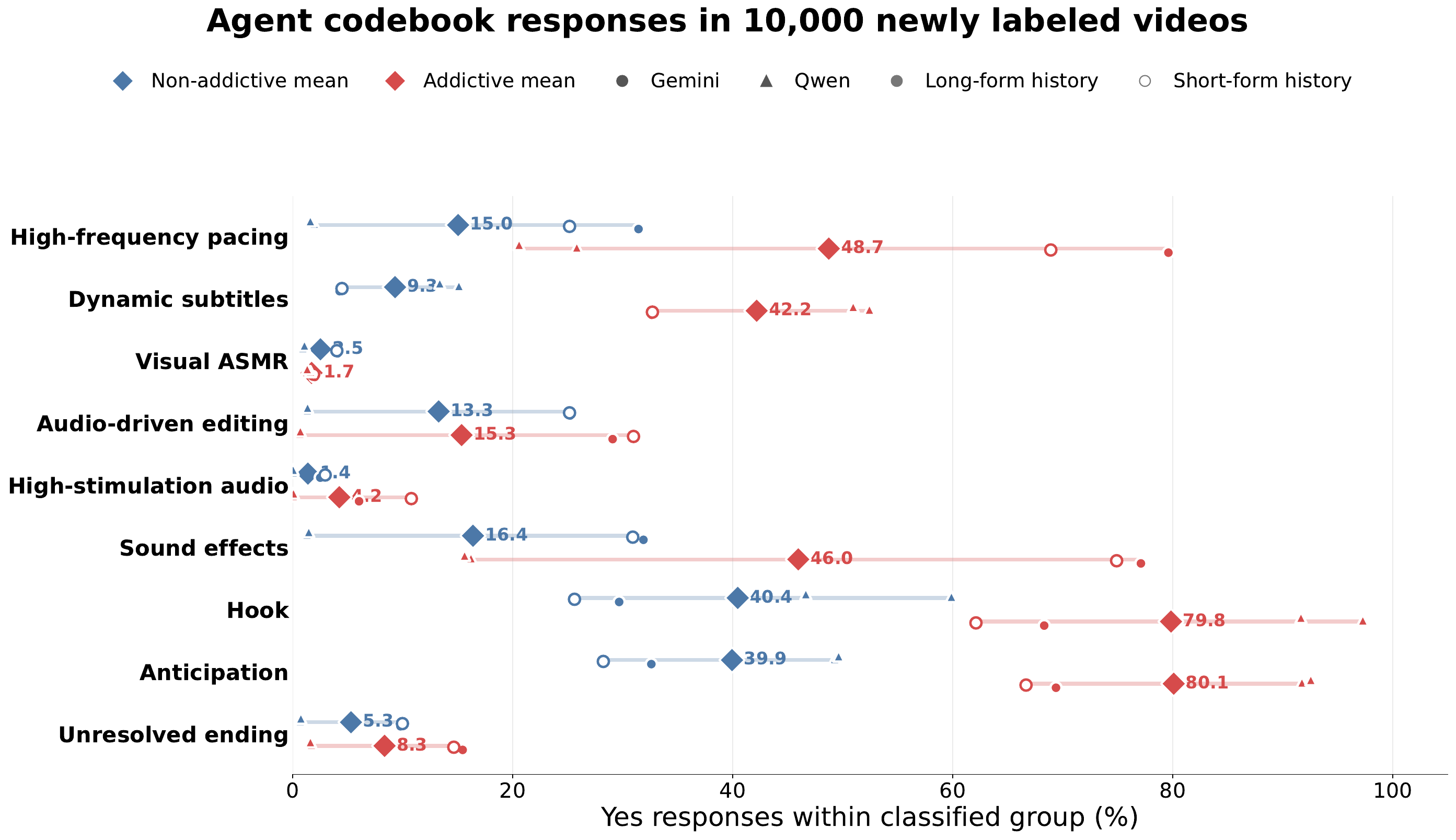}
    \par
    {\small (b) Feature profiles across classified videos.\par}

   \caption{Agent judgments on 497 human-annotated videos used to develop and Agent judgments on 497 human-annotated videos used to develop and evaluate the classifier, and 10,000 additional videos labeled by the final classifier. (a) Positive agreement by codebook feature. The human--human row compares the two annotators; each agent row averages its positive agreement with both annotators. (b) Feature endorsement in videos classified as addictive and non-addictive. Bars show the mean percentage of positive responses across the four agents within each class; markers show individual agents.
}
    \label{fig:agent-video-analysis}
\end{figure}

\subsection{Model and Persona Complementarity}
Repeated runs of neutral Gemini produce highly stable response profiles over the nine codebook questions, with a mean between-run standard deviation of 0.010 in the proportion of positive responses and a maximum of 0.017. 
Social media agents exhibit substantially greater between-agent variation. 
For example, the standard deviation of positive-response rates for the \textit{Hook} category is 0.017 across neutral Gemini reruns and increases to 0.049 across persona-conditioned agents. 
Importantly, this variation is not driven solely by random decoding noise. 
When the same social media agent is evaluated repeatedly over the same set of videos, its response distribution remains relatively stable across runs, with a maximum standard deviation below 0.02 for any individual codebook question.
In contrast, the range of mean positive-response rates across different agents reaches as high as 0.27 for some codebook questions.
Together, these results suggest that persona conditioning produces persistent, agent-specific differences in codebook response patterns.

Training classifiers on individual codebook responses can produce different errors across videos. 
However, these classifiers are not independent, and many of them fail on similar sets of videos.
We quantify this using the mean pairwise correlation between binary classifier error vectors.
Four classifiers trained on neutral Gemini reruns and four randomly selected Gemini social media agents produce nearly identical mean pairwise error correlations, $0.480$ and $0.482$, respectively.
Thus, persona conditioning alone does not guarantee complementary errors, and persona choice matters substantially for classifier performance. 
Under oracle selection among Gemini personas, the mean pairwise error correlation drops to $0.384$ for the exact-best subset of four personas.
The model family provides an additional source of complementarity: randomly selecting two Qwen and two Gemini classifiers yields a mean pairwise error correlation of 0.329.
As shown in the classification results, aggregating appropriately selected classifiers can improve predictive performance.
The remaining problem is therefore how to identify complementary agents without access to test labels.

To take full advantage of complementary errors, an aggregation method would ideally decide which agents to rely on for each individual video. 
Such an aggregator would require learning an additional mapping to select agents based on video-specific information, such as video representation or the agents' own outputs. 
With only 497 labeled videos, training and validating such a model is difficult and would introduce substantial overfitting risk.
We therefore use a simpler global strategy: greedy selection on the validation set.
The resulting selected Gemini--Qwen panel achieves a mean pairwise error correlation of $0.303$.
This provides a practical way to exploit complementary error patterns while avoiding the additional data requirements of a video-dependent routing model.

\subsection{Analyzing 10000 Labeled Videos}

The final \textbf{labeling panel included} four persona-conditioned agents:
two Gemini and two Qwen. The Gemini agent representing a long-form
video user described a loyal lifestyle follower interested in
practical imitation, while the agent representing a short-form
video user described a calm, self-improvement-oriented viewer.
The two Qwen agents both represented long-form video users:
a family- and community-oriented advice giver and a faith-oriented
community elder, respectively. Their adapted SVAS-6 scores were
15, 9, 16, and 11, respectively, placing two below the reference
threshold of 15 and two at or above it. Although none scored far
above this threshold, the panel incorporated variation in model,
user interests, viewing-history type, and simulated questionnaire
responses.

\textbf{Comparing agent and human annotators' responses} on 
497 videos, human--human positive agreement was consistently higher
than human--agent positive agreement across all nine features
(Figure~\ref{fig:agent-video-analysis}a).
The selected Gemini agents aligned more closely with human judgments
on eight of nine features, while the selected Qwen agents showed
higher agreement on dynamic subtitles.
The contrast was particularly pronounced for sound effects:
Gemini agents achieved approximately 56\% positive agreement with
humans, compared with 23--24\% for Qwen agents and 80.5\% between
humans. Qwen agents also showed little positive agreement with humans
on high-stimulation audio and unresolved ending.
Human--human agreement was lowest for hook and unresolved ending,
suggesting that these features were less consistently identified even
by human annotators.
These results show that agents differ from human annotators in ways
that vary across models. A classifier trained on their responses can
learn to account for these differences when predicting video labels.
  
Across 10,000 labeled videos, the aggregate profiles separated videos
classified as addictive and non-addictive most strongly on
\textbf{hook}, \textbf{anticipation}, \textbf{high-frequency pacing},
\textbf{sound effects}, and \textbf{dynamic subtitles}
(Figure~\ref{fig:agent-video-analysis}b).
Individual responses also varied substantially, particularly between
the selected Gemini and Qwen agents on pacing and sound effects,
showing that the aggregate profiles combine different patterns of
features.
Moreover, the label was also associated with content category.
Among categories containing more than 200 videos, the highest
proportions classified as addictive were \textbf{Gaming} (70.0\%),
\textbf{Film \& Animation} (54.4\%), and \textbf{Entertainment} (48.7\%);
the lowest were \textbf{News \& Politics} (24.2\%),
\textbf{Science \& Technology} (31.7\%), and \textbf{Sports} (38.5\%).
Every category containing at least 50 videos had at least 24.2\%
classified as addictive, suggesting that potentially addictive
presentation occurs across a wide range of topics.

The analyzed features suggest a \textbf{common production pattern among
videos classified as addictive}: an opening hook captures attention,
anticipation creates a reason to continue watching toward a promised
reveal or outcome, and high-frequency pacing, changing subtitles,
and sound effects sustain stimulation throughout. 
This style emphasizes maintaining attention through techniques
familiar to users of short-form video platforms. Their prevalence
across diverse topics suggests that potentially addictive design
is embedded in ordinary content production, creating concern
about its widespread use and ease of replication.

\section{Related Work}

\subsection{Problematic short-form video use}

\textbf{Impact of short-video addiction.} Short video addiction (SVA) affects attention and self-control, with additional but less frequent effects on memory, decision-making, negative cognitive bias, loss aversion, and cognitive engagement~\cite{mona2026sva, alleimon2025reels}. 

\textbf{Measuring problematic short-form video use.} 
Existing measures of SVA commonly take the form of self-report surveys.
Several widely used scales are based on the six-component model of addiction: salience, mood modification, tolerance, withdrawal, conflict, and relapse ~\cite{griffiths2005components}.  The TikTok Addiction Scale maps these components to fifteen questions~\cite{galanis2024tiktokaddictionscale}, later condensed into a six-item survey~\cite{galanis2026ttassf}, the TikTok Addiction Scale Short-Form. Another six-item survey, the Short-Videos Addiction Scale (SVAS-6), generalizes from the TikTok use case to short-videos across platforms, with one question per component~\cite{katsiroumpa2025svas6}. A parallel survey lineage runs through the Bergen Facebook Addiction Scale~\cite{andreassen2012facebook}, which Jiang et al. adapted for short-video addiction among Chinese adolescents and also called SVAS~\cite{jiang2025svas}. Other questionnaires target specific populations, such as a fifteen-item scale for middle school students (SVAS-MSS)~\cite{ye2025svas-mss} and the College Student's Short Video Addiction Scale, which replaces the components model with derivations from withdrawal, escapism, loss of control, and inefficiency~\cite{liu2025temporal}.
These scales rely on direct human self-report, limiting their scalability across large or behaviorally defined populations.

\subsection{LLM Human Simulation}

LLMs can generate social-media discussions that are difficult for humans to distinguish from real human discussions~\cite{bouleimen2026collective}.
Moreover, LLMs have been shown to be effective at reproducing aggregate response distributions of human populations in social science studies~\cite{argyle2023outofone,aher2023usinglargelanguagemodels}.
However, these simulations are not perfect and can exhibit biases and flatten within-group variation~\cite{santurkar2023opinionslanguagemodelsreflect,wang2025largelanguagemodelsreplace}.
Persona conditioning can improve simulation when persona characteristics are predictive of human responses~\cite{hu2024quantifyingpersonaeffectllm}, while mixture-of-personas methods can improve population-level alignment and diversity~\cite{bui2025mixture}.
Together, these works suggest that aggregate human simulation with LLMs is feasible, 
but fidelity is only established relative to a specific target and reference dataset.
Therefore, we develop both user simulations and a direct method for measuring how faithfully they mimic real users, which fits our use case.


\subsection{Psychological Models of Addiction}


\textbf{Explanatory models at the user and platform level.} The information quality/system quality model embeds a Stimulus-Organism-Response structure: features of the content environment, namely information quality and system quality (the stimulus), support an internal flow state of enjoyment, concentration, and time distortion (the organism), which drives addictive behavior (the response) ~\cite{qin2022addiction}. In a related work, social media addiction is attributed to the interaction between platform affordances and users' attachment to the application~\cite{zhang2019shortform}. Both models are aggregated over a whole platform experience, whereas our model for short-form video addiction analysis operates on a single video. 

\textbf{Feature-level and content-level modeling.} Closest to our aim are studies that engage content directly. Tian, Bi, and Chen relate short-form video features to users' addiction behavior, identifying which feature perceptions predict addiction~\cite{tian2022features}. This connects addiction to design, but not to an individual video. A similar work is of Xie et al., who predict the mental health impact of individual short-form videos from their content using a knowledge-guided neural topic model~\cite{xie2026short}. This demonstrates that per-video, content-level modeling of human impact is feasible, but targets a different construct (mental health impact) than addictive design. Our work builds a method to identify the addictive design in individual videos.

\section{Conclusion and Future Work}

\subsection{Conclusion}
This paper introduces a methodology for constructing social media agents from public YouTube comment histories and using them to study problematic short-form video use from both the user and content perspectives. At the user level, we compare short- and long-form video populations using an adapted SVAS-6 questionnaire and find substantially higher addiction-related tendencies among short-form video users, with an average score difference of approximately 2.4 points. Building on this result, we extend the analysis to individual videos by using social media agents to answer a psychologically grounded codebook and aggregating their responses into a video-level classifier. Starting from a manually annotated dataset of 500 short-form videos, the resulting classifier achieves strong predictive performance and can be applied at scale. When applied to 10,000 YouTube Shorts, it classifies approximately 31\% as containing addiction-related characteristics. 
Together, these findings demonstrate how social media agents can support scalable analysis of problematic short-form video use at both the user and content levels, providing a new framework for studying a growing concern in modern social media.


\subsection{Future work}
Several directions for future work follow from our findings.
\textbf{First}, our content-level analysis intentionally focuses on properties observable within individual videos and does not model platform-level factors such as recommendation algorithms or interface design. Future work could combine these sources of information to study how video characteristics interact with the broader platform environment.
\textbf{Second}, future work could explore richer representations of individual users. Alternative conditioning methods, such as fine-tuning, or additional behavioral information may better capture individual differences and improve agent fidelity.
\textbf{Third}, our results show that persona-conditioned agents produce distinct response and error patterns, but identifying complementary agents without labeled validation data remains difficult. Developing label-efficient methods for agent selection could be helpful in other tasks in which user perspective carries predictive information, including subjective content moderation and opinion or preference modeling.


\section*{Ethical Considerations}

This work raises ethical considerations through its use of public data and the potential misuse of social media agents and the addiction classifier. 

Despite part of the YouTube Terms of Service being consent to data usage in the YouTube Data API, there is still the ethical question if users' data should be used in a domain they did not originally intend for it to be used in. The commenters in the videos did not write their comments with the intention of it being used to build LLM personas. To reduce potential for future misuse of user data, we only collected a mapping of user IDs to comments, retaining no other user data. Additionally, all personally identifiable information, including names and user IDs, was removed from comments before processing, and no raw comment datasets or identifying information will be made public. 

Social media agents that mimic user behavior could be misused for impersonation or targeted manipulation. A malicious entity could use the personas for purposes of deceit. Furthermore, agents trained on user data leaves room for stereotypes or biases to transfer onto persona cards. To reduce this risk, we used a broad and topical range of keyword searches from which the video comments were chosen from. 

The addiction classifier could be misused to identify videos with more addictive characteristics to purposefully induce addictive tendencies in users. This could potentially increase problematic short-form video consumption. 

\bibliographystyle{ACM-Reference-Format}
\bibliography{references}

\end{document}